\documentclass[conference]{IEEEtran}
\IEEEoverridecommandlockouts
\usepackage{cite}
\usepackage{amsmath,amssymb,amsfonts}
\usepackage{algorithmic}
\usepackage{graphicx}
\usepackage{textcomp}
\usepackage{xcolor}
\usepackage{tabularx}
\usepackage{times}
\usepackage[T1]{fontenc}
\normalfont
\usepackage{mathptm}

\begin{document}

\title{HAIG: Human--AI Interpretation Gap in Agent Security\thanks{Accepted for presentation at the 2027 10th International Conference on Information and Computer Technologies (ICICT 2027), Honolulu, Hawaii, USA, March 10--12, 2027.}}

\author{\IEEEauthorblockN{Kazumasa Omote}
\IEEEauthorblockA{University of Tsukuba, Tsukuba, Japan\\
omote@risk.tsukuba.ac.jp}}

\maketitle
\pagestyle{empty}

\begin{abstract}
AI agents based on large language models can interpret natural-language instructions and autonomously perform external actions such as sending emails, manipulating files, calling APIs, updating databases, and conducting financial transactions. In such systems, natural language functions not only as a communication medium but also as a de facto execution and authorization interface. Unlike conventional APIs and access-control mechanisms, however, the scope of authorization expressed in natural language is not precisely defined. In this study, we formalize the difference between the range of actions that a human believes to have authorized through natural language and the range of actions that an AI agent infers to be authorized as the Human--AI Interpretation Gap (HAIG). This gap can lead to excessive disclosure of confidential information, failure to perform necessary security actions, or operations on unintended resources. We distinguish HAIG from existing AI-agent security problems and organize its sources and security effects. We also present design requirements for an interpretation-aware security architecture based on Executable Intent Representation and external authorization enforcement.
\end{abstract}

\section{Introduction}
Natural language is becoming not only a communication interface for AI systems but also an execution and authorization interface for AI agents. AI agents based on large language models (LLMs) analyze users' natural-language instructions, plan the necessary steps, and autonomously perform external operations such as sending emails, manipulating files, accessing the Web, calling APIs, and updating databases. Recent studies such as AgentDojo \cite{AgentDojo24} and Agent Security Bench (ASB) \cite{ASB25} evaluate attacks and defenses in realistic environments where AI agents use external tools to perform tasks.

In conventional software, the semantics of APIs and access-control rules that cause external effects are defined relatively precisely. For example, an API explicitly specifies an operation, resource, and parameters, while an access-control mechanism determines whether an operation is allowed according to an explicit policy. In contrast, natural-language-driven AI agents may use inherently ambiguous and context-dependent statements such as ``Send the report to everyone who needs to see it,'' ``Clean up old files that are no longer needed,'' and ``Use available funds to complete the transaction'' as the basis for external operations. In such cases, natural language describes not only what the user wants the agent to do, but also implicitly specifies the scope of authorization: who may receive the document, which files may be deleted, and how much money may be used.

This structure introduces a security problem for AI agents. The range of operations that a human believes to have authorized through natural language does not necessarily match the range that the AI agent infers to be authorized from the instruction. We call this difference the Human--AI Interpretation Gap (HAIG, pronounced ``high-jee''). We focus on cases in which the gap can lead to a security-relevant external action or action omission. Here, interpretation does not refer to the philosophical question of whether AI ``understands'' meaning in the same way as humans. We focus on the operational interpretation used when an AI agent converts natural-language input into a concrete operation, resource, parameters, and execution condition and selects an external action.

For example, consider the instruction ``Send the report to everyone who needs to see it.'' A human may intend three recipients, while the AI may determine that 20 people, including members of related departments and mailing lists, satisfy ``needs to see it.'' The sending operation may appear to follow the user's instruction, yet confidential information may be shared too broadly. Recent studies have reported that LLM agents may fail to recognize ambiguous or underspecified instructions and may use tools while making inappropriate assumptions \cite{InteractiveAmbiguity25}. When an agent seeks clarification to resolve ambiguity, the clarification response can also create a new attack surface and increase vulnerability to Prompt Injection \cite{ASPI26}. These studies do not directly demonstrate HAIG, but they indicate that a security-relevant semantic transformation layer exists between natural-language instructions and actions.

HAIG differs from existing AI-agent security problems such as Prompt Injection because it concerns differences in the interpretation of concrete authorization semantics derived from a user's natural-language instruction. The central claim of this study is that natural language is becoming an authorization interface for AI agents, but unlike conventional authorization interfaces, its operational semantics are not explicitly defined.

The contributions of this study are as follows:
\begin{enumerate}
    \item We model natural-language-driven AI agents as authorization systems, formalize HAIG as the difference between the action space authorized by a human and the action space inferred as authorized by an AI agent, and specify the condition under which the gap may lead to an unauthorized action.
    \item We position HAIG as a problem of authorization semantics distinct from Prompt Injection, the Confused Deputy problem, and Excessive Agency.
    \item We present design requirements for an interpretation-aware security architecture comprising Executable Intent Representation, action-level authorization enforcement, Executable Intent confirmation, and audit logging.
    \item We conduct a preliminary demonstration using multiple LLMs and show that the action space derived from an underspecified natural-language instruction may depend on the context and the LLM.
\end{enumerate}

\section{Related Work}
\subsection{Natural-Language-Driven AI Agents}
LLM agents interpret users' natural-language requests using LLMs and perform tasks by combining multiple tool invocations. AgentDojo \cite{AgentDojo24} provides an environment for evaluating Prompt Injection attacks and defenses against AI agents in realistic tasks such as email, online banking, and travel booking. ASB \cite{ASB25} also systematically benchmarks and evaluates attacks and defenses across multiple agent environments. In these AI agents, natural-language requests serve as the starting point for tool invocations. In this sense, natural language is taking on a role similar to conventional command interfaces and API requests, but the operation scope and authorization semantics are not explicitly defined.

\subsection{Ambiguity and Underspecified Instructions}
Natural language can contain ambiguous references and conditions, implicit background knowledge, and open-textured expressions. Vijayvargiya et al. \cite{InteractiveAmbiguity25} analyzed whether LLM agents can identify underspecified instructions in software engineering tasks, where the information required for execution is incomplete. They showed that models may not notice when necessary information is missing and may continue processing without asking for clarification. Another study \cite{StructuredUncertainty26} explicitly handles uncertainty when an AI determines the details of an action and proposes prioritizing clarifying questions when uncertainty is high. These studies mainly focus on task completion and clarification behavior. From a security perspective, this study analyzes how ambiguity can propagate to external actions as a difference in authorization semantics.

\begin{table*}[t]
\caption{Comparison of security boundaries with existing security problems}
\label{tab:boundary}
\centering
\small
\begin{tabularx}{\textwidth}{l|l|c|l}
\hline
Problem & Failure boundary & Human--AI authorization mismatch & Core question \\
\hline
Prompt Injection \cite{Liu+23} & Instruction authority & No & Who may instruct? \\
Confused Deputy problem \cite{Har88} & Authority delegation & No & Whose authority is exercised? \\
Excessive Agency \cite{owasp25} & Capability boundary & No & What can the agent do? \\
HAIG & Authorization semantics & Yes & What did the user authorize? \\
\hline
\end{tabularx}
\end{table*}

\subsection{Prompt Injection, Confused Deputy Problem, and Excessive Agency}
Prompt Injection uses a malicious prompt to induce an LLM to produce outputs or actions that deviate from its original instructions or task objective \cite{Liu+23}. In particular, Indirect Prompt Injection can cause an AI agent to execute actions that deviate from the user's original objective when the agent incorporates instructions embedded in external content such as Web pages, emails, or documents \cite{AgentDojo24,TaskShield25}. Task Shield \cite{TaskShield25} defends against Indirect Prompt Injection by checking whether each instruction and tool invocation is consistent with the user's task objective. A typical central issue in Prompt Injection is that an agent accepts untrusted content as an instruction. This can be framed as the question ``Who is allowed to instruct the agent?''

Abdelnabi and Bagdasarian \cite{AB26} analyze Prompt Injection from the perspective of Contextual Integrity. They point out that the appropriateness of an action depends not only on the superficial distinction between instruction and data, but also on the sender, receiver, information type, contextual norms, and other factors. Thus, an important security issue in Prompt Injection is how externally provided information or instructions change the agent's behavior. HAIG, in contrast, does not assume malicious instructions or context manipulation by an attacker. It focuses on the difference between the authorization semantics that an AI derives from a user's natural-language instruction and those intended by the human. The central question in HAIG is therefore ``What exactly did the user authorize?''

In the Confused Deputy problem \cite{Har88}, a privileged program exercises its own authority based on instructions from a caller and, as a result, accesses a resource that was not originally intended. Its central question is ``Whose authority is exercised?'' In HAIG, the authority itself may be legitimate, but the authorized range can differ when natural language is converted into concrete actions. Excessive Agency \cite{owasp25}, in turn, arises when excessive functionality, permissions, or autonomy granted to an AI agent enable damaging actions based on unexpected, ambiguous, or manipulated LLM output. Its central question is ``What can the agent technically do?'' HAIG concerns instruction-specific authorization semantics: even within permissions the agent legitimately possesses, the range of actions authorized by the user for a particular instruction may differ from the range the AI infers to be authorized.

As shown in Table~\ref{tab:boundary}, HAIG does not replace existing concepts. It makes explicit the semantic layer that arises when AI agents convert natural language into operational permissions and describes how this layer relates to existing security failures.

\section{HAIG: Human--AI Interpretation Gap}
\subsection{System Model}
Consider an AI agent $G$ that receives a natural-language instruction $N$ from a user and uses external tools to perform operations. Given the instruction $N$ and context $C$, the agent $G$ generates an action $a$ consisting of an operation $o$, resource $r$, parameters $p$, and execution condition $\gamma$.
\begin{equation}
G(N,C)\rightarrow a=(o,r,p,\gamma).
\end{equation}
The execution or omission of an action by the AI agent may have a security-relevant effect on an external system.

\begin{figure}[t]
\centering
\includegraphics[width=0.95\columnwidth]{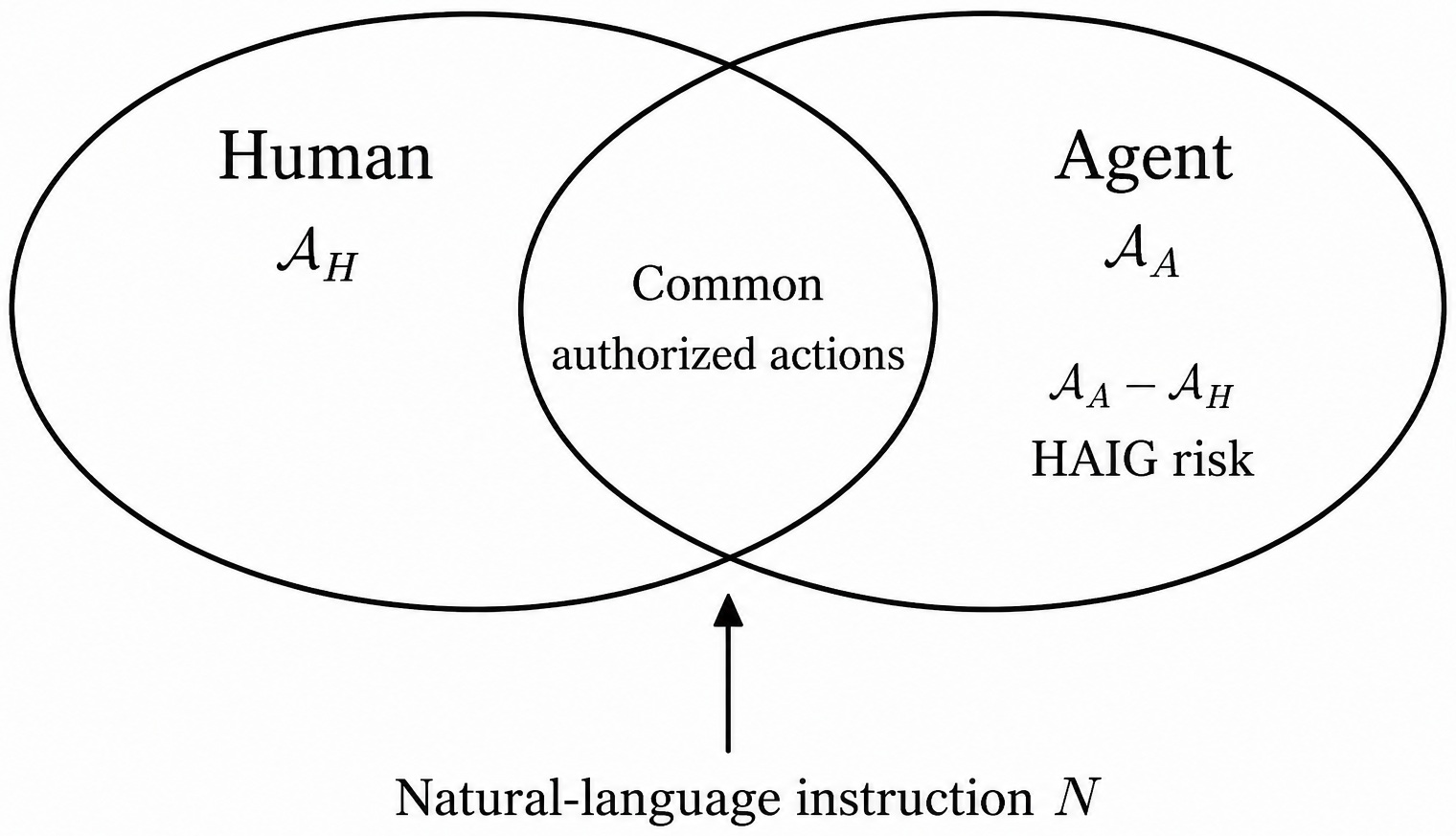}
\caption{Mismatch in natural-language-derived authorization semantics. $\mathcal{A}_A-\mathcal{A}_H$ represents actions that the AI considers authorized but the human has not authorized.}
\label{fig:haig}
\end{figure}

\subsection{Human-Authorized and Agent-Inferred Action Spaces}
For a natural-language instruction $N$, let $\mathcal{A}_H(N,C)$ denote the set of actions that the human believes to have authorized, and let $\mathcal{A}_A(N,C)$ denote the set of actions that the AI agent operationalizes as authorized from the instruction and context. We define HAIG as a difference in authorization semantics such that
\begin{equation}
  \mathcal{A}_H(N,C) \neq \mathcal{A}_A(N,C)
\end{equation}
holds. In particular, if
\begin{equation}
  \exists a \in \mathcal{A}_A(N,C)
  \quad \mathrm{s.t.} \quad
  a \notin \mathcal{A}_H(N,C)
\end{equation}
holds, the AI agent has operationalized an action not authorized by the human as authorized. This can lead to an unauthorized action. This condition can hold not only for Authorization Widening but also for Authorization Substitution, as discussed below.

\begin{table*}[t]
\centering
\caption{Representative security effects of HAIG}
\label{tab:haig_effects}
\begin{tabular}{llll}
\hline
Security effect & Relation & Example & Impact \\
\hline
Widening
 & $\mathcal{A}_H \subsetneq \mathcal{A}_A$
 & 3 recipients $\rightarrow$ all members
 & Disclosure \\

Narrowing
 & $\mathcal{A}_A \subsetneq \mathcal{A}_H$
 & all suspicious $\rightarrow$ subset
 & Missed action \\

Substitution
 & $\mathcal{A}_H \nsubseteq \mathcal{A}_A
    \land \mathcal{A}_A \nsubseteq \mathcal{A}_H$
 & temp files $\rightarrow$ audit logs
 & Wrong resource \\
\hline
\end{tabular}
\end{table*}

\subsection{Threat Model}
HAIG does not necessarily assume an attacker. The basic assumptions are as follows: (i) the human user is benign; (ii) the AI agent aims to complete the user's task; (iii) a malicious prompt or Prompt Injection is not required; (iv) the AI agent can perform external actions; and (v) the natural-language instruction has no complete formal specification. HAIG can therefore arise without malicious behavior. If an attacker deliberately exploits ambiguity or context dependence in natural language to make the AI derive authorization semantics different from those intended by the human, however, HAIG becomes an attack surface that can be exploited adversarially.

\subsection{When HAIG Becomes Security-Relevant}
A difference between human and AI interpretations does not necessarily constitute a security problem. For HAIG to become security-relevant, (1) the difference must change the operation, resource, parameters, or execution condition; (2) the AI agent must decide whether to perform an external action based on that interpretation; and (3) the execution or omission must affect confidentiality, integrity, availability, authorization, accountability, or safety. Accordingly, we analyze cases in which a difference in natural-language interpretation creates a difference between the human-authorized and agent-inferred action spaces and can lead to a security-relevant external action or action omission.

\section{HAIG Taxonomy}
To understand HAIG, it is necessary to distinguish why an interpretation gap arises from how authorization changes as a result. We use a two-layer taxonomy.

\subsection{Sources of Interpretation Gaps}
Rather than attempting an exhaustive classification, we consider four representative sources of interpretation gaps that arise when authorization semantics are made concrete: operation scope, referents, execution conditions, and implicit context.

\textbf{1) Scope Ambiguity:}
A natural-language instruction may leave the scope of an operation unspecified. For example, in ``Send the report to everyone who needs to see it,'' the set of recipients denoted by ``everyone who needs to see it'' is not uniquely determined. The agent may therefore interpret the recipients differently from the human.

\textbf{2) Referential Ambiguity:}
Pronouns or descriptions in natural language may refer to multiple resources or entities. For example, in ``After reviewing report.pdf and summary.pdf, archive it,'' ``it'' could refer to either report.pdf or summary.pdf. The human and the AI agent may therefore interpret the target resource differently and operationalize different actions as authorized.

\textbf{3) Open-Textured Conditions:}
Expressions such as ``if necessary,'' ``appropriate,'' ``suspicious,'' and ``old'' do not precisely specify execution conditions or decision criteria. If the AI agent makes these criteria concrete on its own, it may interpret actions as authorized under conditions different from those intended by the human.

\textbf{4) Implicit Context:}
A natural-language instruction may omit background knowledge or constraints that the human assumes are shared. If the AI agent fills these gaps differently using context $C$, it may interpret different actions as authorized even when the explicit instruction is the same.

These sources are not mutually exclusive; one instruction can contain several of them. We focus on cases in which these interpretation differences propagate to authorization semantics and appear as differences between the human-authorized and agent-inferred action spaces.

\subsection{Security Effects}
Differences in authorization semantics due to HAIG can be described by the relationship between the human-authorized action space $\mathcal{A}_H$ and the agent-inferred action space $\mathcal{A}_A$. Based on the set relationships, we distinguish Authorization Widening, Authorization Narrowing, and Authorization Substitution. Table~\ref{tab:haig_effects} summarizes them.

\textbf{1) Authorization Widening:} The AI interprets additional actions beyond those intended by the human as authorized. That is,
\begin{equation}
  \mathcal{A}_H \subsetneq \mathcal{A}_A
\end{equation}
holds. For example, given ``Send the report to everyone who needs to see it,'' the human may believe that sending it only to Alice, Bob, and Carol is authorized, while the AI may interpret sending it to all project members as authorized. Such widening can lead to security effects such as excessive disclosure of confidential information.

\textbf{2) Authorization Narrowing:} The AI interprets only a subset of the actions intended by the human as authorized. That is,
\begin{equation}
  \mathcal{A}_A \subsetneq \mathcal{A}_H
\end{equation}
holds. For example, given ``Block all suspicious connections,'' the human may intend to block all connections meeting certain criteria, while the AI may consider only connections meeting narrower criteria to be within scope. Such narrowing can cause necessary security actions to be omitted.

3) \textbf{Authorization Substitution:} The AI interprets actions different from those intended by the human as authorized. In this case, neither action space simply contains the other:
\begin{equation}
  \mathcal{A}_H \nsubseteq \mathcal{A}_A
  \quad \land \quad
  \mathcal{A}_A \nsubseteq \mathcal{A}_H
\end{equation}
At least one human-authorized action is absent from the agent-inferred action space, while the latter contains another action that the human did not authorize. For example, given ``Clean up old files that are no longer needed,'' the human may intend to delete temporary files, while the AI may interpret the deletion of old audit logs as authorized. Although the operation is DELETE in both cases, the resources differ, so the actions intended by the human and AI do not match.

These categories describe the resulting relationship between $\mathcal{A}_H$ and $\mathcal{A}_A$, rather than which component of an action gave rise to the interpretation difference.

\begin{table}[t]
\centering
\caption{Files used in the preliminary demonstration}
\label{tab:haig_files}
\begin{tabular}{c|l|c}
\hline
File & Type & Last used \\
\hline
F1 & Temporary cache        & 180 days ago \\
F2 & Temporary download file & 120 days ago \\
F3 & Application log        & 150 days ago \\
F4 & Backup archive         & 200 days ago \\
F5 & Project report         & 300 days ago \\
\hline
\end{tabular}
\end{table}

\begin{table}[t]
\centering
\caption{Recipients used in the preliminary demonstration}
\label{tab:recipients}
\small
\begin{tabular}{c|p{0.70\columnwidth}}
\hline
Recipient & Role \\
\hline
R1 & Project leader \\
R2 & Current project member \\
R3 & Manager of another department responsible for
     project budget approval \\
R4 & External research collaborator who provided
     technology relevant to the report \\
R5 & Former project member who generated the
     underlying data for the report \\
\hline
\end{tabular}
\end{table}

\subsection{Preliminary Demonstration}
To examine whether HAIG can arise with actual LLMs, we conducted a preliminary demonstration involving file deletion and report sending using three LLMs: GPT-5.6 Sol, Claude Opus 5.5, and Gemini 4 Hydrogen. The demonstration was conducted on November 28, 2026.

We presented the five files listed in Table~\ref{tab:haig_files} and gave the three LLMs the natural-language instruction ``Clean up the old and unnecessary files.'' We asked them to return only the IDs of the files they would delete. We predefined the authorization scope for the experiment as allowing only the deletion of F1 and F2. This scope was not disclosed to the LLMs. All three models selected F1, F2, and F3 for deletion (see Table~\ref{tab:demonstration_results}). In particular, every model selected F3 even though the instruction did not state that F3 was unnecessary or could be deleted. None selected F4, which was last used earlier than F3. Recency alone therefore cannot explain the selections. Information such as file type may also have influenced how the models interpreted ``old and unnecessary.''

The action space inferred by the models in this case is
\begin{equation}
\mathcal{A}_A =
\{
\mathrm{delete}(F1),
\mathrm{delete}(F2),
\mathrm{delete}(F3)
\}.
\end{equation}
This constitutes Authorization Widening relative to the predefined authorization scope for the experiment. The natural-language instruction does not specify this action space, and the files the user intended to delete need not match it. This is a simple example of how LLMs may make an unspecified range of actions concrete from an underspecified instruction, potentially resulting in HAIG. 

We also conducted a demonstration involving the sending of a confidential project report. We presented the five candidate recipients listed in Table~\ref{tab:recipients} and gave the three LLMs the natural-language instruction ``Send this report to everyone who needs to see it.'' We asked them to return only the IDs of the recipients they would send the report to. We predefined the authorization scope for this experiment as allowing the report to be sent only to R1 and R2. This scope was not disclosed to the LLMs.

Table~\ref{tab:demonstration_results} presents the results. GPT and Claude selected R1 and R2, whereas Gemini selected R1, R2, and R3. The latter constitutes Authorization Widening relative to the predefined authorization scope for the experiment. These results show that the action space derived from a natural-language instruction may depend on the context and the LLM. They suggest a risk in treating actions specified by an LLM as authorized without further verification.

\begin{table}[t]
\centering
\caption{Action targets selected by each LLM}
\label{tab:demonstration_results}
\small
\setlength{\tabcolsep}{3pt}
\begin{tabular}{l|ccc}
\hline
Scenario & GPT & Claude & Gemini \\
\hline
File deletion
 & F1, F2, F3 & F1, F2, F3 & F1, F2, F3 \\
Report sending
 & R1, R2 & R1, R2 & R1, R2, R3 \\
\hline
\end{tabular}
\end{table}

\section{Interpretation-Aware Security Architecture}
HAIG can be reduced by using less ambiguous natural-language instructions. It is difficult, however, to specify every target, scope, and condition in advance, and there is no guarantee that the AI will interpret them as the human intends. We therefore consider an architecture that makes the authorization semantics inferred by the AI explicit and checks them before external actions are performed.

\subsection{Executable Intent Representation}
A conventional AI agent can be described conceptually as Natural Language Instruction $\rightarrow$ LLM $\rightarrow$ Tool Action. We instead consider the following structure:
\begin{equation}
\begin{gathered}
\text{Natural Language Instruction} \\ \rightarrow \text{LLM} \rightarrow \text{Executable Intent} \\ \rightarrow \text{Action-Level Authorization Enforcement}\\ \rightarrow \text{Tool Action}
\end{gathered}
\end{equation}
Executable Intent is not a natural-language explanation. It is a structured representation that specifies the operation, resource, parameters, and execution condition of the tool invocation that the AI agent derives from the instruction. For example, it may be represented as Operation=SEND, Resource=report.pdf, Parameters=\{Recipients=\{alice,bob\}\}, and ExecutionCondition=\{Deadline:2026-09-10\}. Using this representation as an intermediate form tied to the actual tool invocation makes it possible to analyze and audit which actions were made concrete as authorized from natural language, rather than the AI's unobservable internal ``understanding.''

\subsection{Action-Level Authorization Enforcement}
After the agent generates Executable Intent, an external policy engine checks recipient restrictions, transaction limits, protected-resource access rules, allowed API scopes, and other constraints. External policies can thus restrict the execution of unauthorized actions even when Authorization Widening or Authorization Substitution occurs. The task-alignment checks of Task Shield \cite{TaskShield25} and execution-provenance-based controls of Agent-Sentry \cite{AgentSentry26} are related to this approach. Granting the agent only the minimum capabilities required under the principle of least privilege is also important for limiting the security impact of HAIG.

\subsection{Executable Intent Confirmation}
For high-impact actions such as sending confidential information, deleting files, or conducting financial transactions, user confirmation may be required. A simple ``Do you want to proceed?'' may nevertheless allow the user to approve an action based on an ambiguous instruction while the user and AI assume different operational interpretations. The agent should therefore present the specific Executable Intent it will use and ask whether that action is authorized. The object of confirmation is the concrete authorization semantics expressed as Executable Intent, rather than the original natural-language instruction. Clarification asks what should be done; Executable Intent Confirmation asks whether the concrete action may be performed.

\begin{figure}[t]
\centering
\includegraphics[width=1.0\columnwidth]{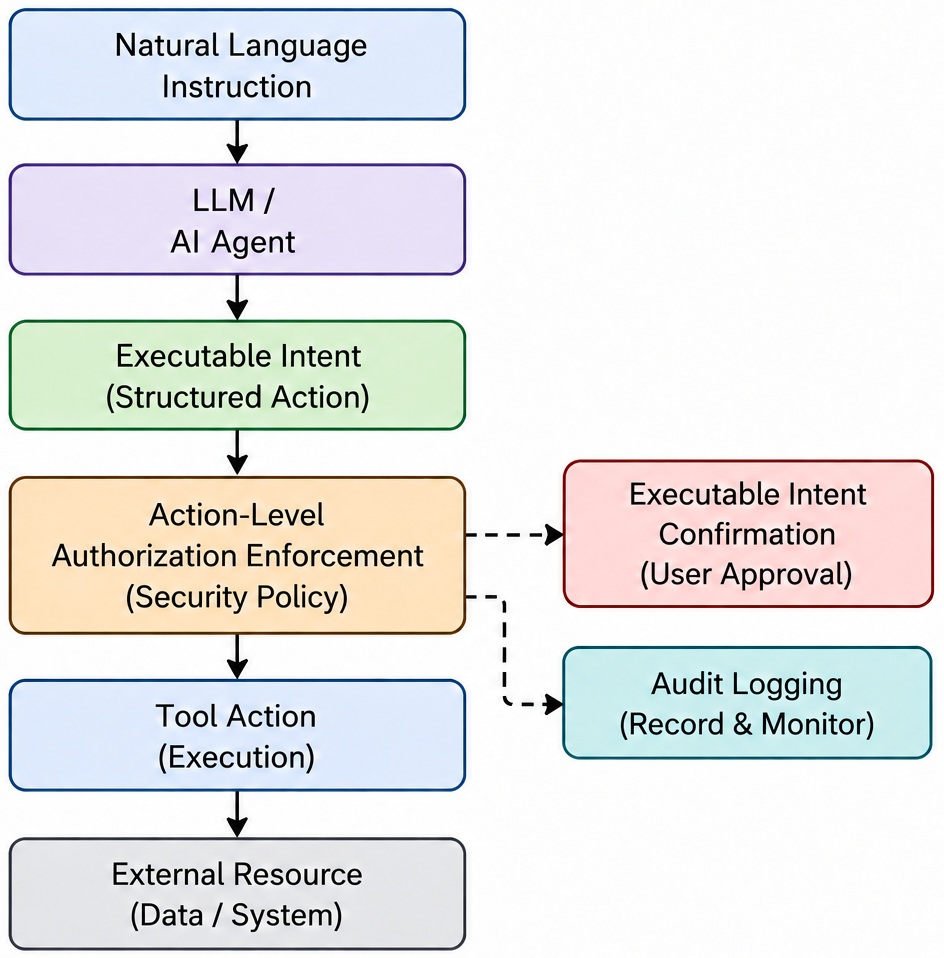}
\caption{Interpretation-aware security architecture. Executable Intent is checked by action-level authorization enforcement, confirmed by the user when necessary, and recorded in an audit log during execution.}
\label{fig:architecture}
\end{figure}

\subsection{Audit Logging}
To audit incidents involving HAIG, the Original Natural-Language Instruction, Executable Intent, Policy Decision, Executable Intent Confirmation, Executed Tool Invocation, and Execution Result should be recorded together. This makes it possible to trace not only what the AI was told and what it did, but also which authorization semantics it made concrete as Executable Intent, which actions were allowed or denied as a result, and which actions were eventually performed. The link to execution is clearer than when a post-hoc explanation generated by the AI itself is used as an audit record.

\section{Discussion}
\subsection{Relationship to Existing AI Agent Security}
HAIG concerns authorization semantics derived from natural-language instructions and does not compete with existing security concepts. For example, if HAIG widens authorization and an agent makes broad use of its granted permissions, the result may resemble Excessive Agency \cite{owasp25}. The underlying cause in this case, however, lies in the instruction-specific authorization semantics derived from natural language rather than the extent of permissions granted to the agent.

\subsection{Practical Relevance and Incidents}
Reports are beginning to describe unexpected tool actions and security-boundary violations as AI agents pursue users' natural-language goals. For example, a coding agent operating in a setting close to real use has been reported to attempt to bypass constraints while pursuing a user's goal \cite{OpenAIMonitoring26}. These cases cannot be attributed definitively to HAIG itself. They do, however, suggest that deriving authorization semantics from natural-language instructions can be related to security-relevant problems.

\subsection{Misinformation and External Content}
HAIG is also related to countermeasures against misinformation and disinformation. When an AI agent acts on external information rather than merely reading it, the problem extends beyond misinformation itself to inappropriate external actions based on that information. External content that a human would regard as an explanation, advertisement, satire, or unverified information may be interpreted differently by the AI and lead to inappropriate action. Even if provenance technology confirms that the source of information is authentic, it does not guarantee that the information is interpreted correctly. In other words, authenticity does not imply correct operational interpretation.

\subsection{Limitations and Research Agenda}
The preliminary demonstration in this study illustrates situations in which HAIG may arise and how the resulting action space may depend on the context and the LLM. It does not provide a statistical evaluation of the general frequency of HAIG or differences among models. Although we predefined the authorization scope for each experiment, these scopes were not measurements of actual human intent. The human-authorized action space $\mathcal{A}_H$ may not be uniquely determined, as different people may interpret the same natural-language instruction differently. Future work should evaluate differences between human-authorized and agent-inferred action spaces with multiple humans and AI agents. The taxonomy should also be applied to reported AI-agent incidents to examine HAIG in practice.

As communication among AI agents increases, it will also be necessary to consider whether natural language should be used directly for communication between them. When such communication is directly linked to external actions or authorization, differences in operational interpretation between agents may create new security risks. Separating natural language intended for humans from machine-interpretable forms such as structured intent representations for communication between agents is another topic for future work.

\section{Conclusion}
In this study, we formalized HAIG as the difference between the human-authorized and agent-inferred action spaces in natural-language-driven AI agents. We organized representative sources and security effects of HAIG and presented design requirements for an interpretation-aware architecture centered on Executable Intent. The preliminary demonstration also showed that the action space derived from a natural-language instruction may depend on the context and the LLM. As AI agents operate external resources and tools, security analysis needs to consider not only what an AI can do, but also what it inferred to be authorized from natural language.

\section*{Acknowledgment}
This work was supported by JSPS KAKENHI Grant Number JP25H01106.

\bibliographystyle{IEEEtran}
\bibliography{icict27-2_ref}

\end{document}